\pdfoutput=1
\documentclass[11pt,a4paper]{article}
\newcommand{\bylayout}[2]{#1}
\usepackage[a4paper,margin=1in]{geometry}
\usepackage{amsmath}
\usepackage{amsthm}
\usepackage[font=small,labelfont=bf,labelsep=period]{caption}
\usepackage{microtype}
\AddToHook{env/tabular/begin}{\microtypesetup{protrusion=false}}
\AddToHook{env/longtable/begin}{\microtypesetup{protrusion=false}}

\theoremstyle{plain}
\newtheorem{theorem}{Theorem}
\newtheorem{lemma}{Lemma}
\newtheorem{corollary}{Corollary}

\theoremstyle{definition}
\newtheorem{definition}{Definition}
\theoremstyle{remark}

\theoremstyle{plain}

\makeatletter
\def\@floatboxreset{\reset@font\small\@setminipage}
\def\institute#1{\gdef\@institute{#1}}
\let\@institute\@empty

\providecommand{\titlerunning}[1]{}
\providecommand{\authorrunning}[1]{}
\renewcommand{\maketitle}{\par\begingroup
  \renewcommand{\thefootnote}{\@fnsymbol\c@footnote}%
  \centering
  {\LARGE\bfseries\@title\par}\vskip 1.5em
  {\large\def\and{\unskip,\ }\@author\par}\vskip 0.75em
  {\small\@institute\par}\vskip 2em
  \thispagestyle{plain}\@thanks
  \endgroup
  \setcounter{footnote}{0}\global\let\@thanks\@empty}
\newcommand{\keywords}[1]{\par\addvspace\medskipamount
  {\noindent\textbf{Keywords:}\enspace\ignorespaces
   \def\and{\ifhmode\unskip\nobreak\fi\ $\cdot$\ }#1\par}}
\let\@lx@bibliography\thebibliography
\renewcommand{\thebibliography}[1]{\@lx@bibliography{#1}\raggedright
  \setlength{\itemsep}{0pt plus 1pt}}
\makeatother
 \providecommand{\titlerunning}[1]{}
\providecommand{\authorrunning}[1]{}
\usepackage[T1]{fontenc}
\usepackage[utf8]{inputenc}
\usepackage{amsmath,amssymb}
\usepackage{array}
\usepackage{booktabs}
\usepackage{longtable}
\usepackage{listings}
\usepackage{xcolor}
\usepackage{graphicx}
\usepackage{needspace}
\usepackage{hyperref}
\usepackage{url}

\lstdefinelanguage{lean}{
  keywords={theorem,lemma,def,noncomputable,structure,instance,by,fun,let,
    have,show,with,match,if,then,else,import,open,namespace,end,variable,
    private,set_option,calc,induction,intro,exact,refine,obtain},
  sensitive=true, comment=[l]{--}, morecomment=[s]{/-}{-/},
}
\newcommand{\Lean}{Lean~4}
\newcommand{\mathlib}{\textsf{Mathlib}}
\newcommand{\leanfl}{\textsf{Lean4FL}}
\newcommand{\sampcert}{\textsf{SampCert}}
\newcommand{\R}{\mathbb{R}}
\newcommand{\E}{\mathbb{E}}
\newcommand{\TV}{\mathrm{TV}}
\newcommand{\norm}[1]{\lVert #1\rVert}
\newcommand{\declbrk}{\textunderscore\allowbreak}
\newcommand{\decl}[1]{\texttt{\upshape\let\_\declbrk #1}}
\newcolumntype{L}[1]{>{\raggedright\arraybackslash}p{#1}}
\newcommand{\figwidth}{0.62\textwidth}
\newcommand{\auditsize}{\small}
\newcommand{\auditA}{0.235\linewidth}\newcommand{\auditB}{0.41\linewidth}\newcommand{\auditC}{0.26\linewidth}

\newcommand{\AFFIL}{Netaji Subhas University of Technology, New Delhi, India}

\newcommand{\ourname}{A.~Sharma, K.~Parewa, S.~Kumar%
}

\hypersetup{hidelinks,pdftitle={Machine-Checked Lower Bounds for Private and Byzantine-Robust Aggregation}}
\hypersetup{pdfauthor={Anuj Sharma, Kunal Parewa, Suresh Kumar}}%
\begin{document}

\title{Machine-Checked Lower Bounds for Private and Byzantine-Robust Aggregation}
\titlerunning{Lower Bounds for Private and Byzantine-Robust Aggregation}
\author{Anuj Sharma \and Kunal Parewa \and Suresh Kumar}
  \authorrunning{A. Sharma, K. Parewa and S. Kumar}
  \institute{\AFFIL}
\date{}
\maketitle

\begin{abstract}
Robust aggregation rules for federated learning come with upper bounds on their error.
Lower bounds, which hold for every rule, show when no better rule exists and
what privacy and Byzantine robustness cost together. We give machine-checked lower bounds for Byzantine-robust
and differentially private aggregation, in \Lean{} on top of \mathlib{}, with no
unproved steps and only the three standard axioms.

First, with $n$ clients the breakdown point is $n/2$ in two senses: no rule is accurate once half the
clients are corrupted, every translation-equivariant rule breaks down there, and below
it the trimmed mean is exact on agreeing honest clients and bounded under replacement.
Second, against $f$ Byzantine clients a probability-free two-worlds argument gives the error floor
$\tfrac{\sigma}{2}\sqrt{f/(n-2f)}$ under an honest variance budget $\sigma^2$, for deterministic
rules and randomized mechanisms; an oblivious adversary already forces it, and it grows
without bound as $2f\to n$. Third, for a single mechanism that is
$\varepsilon$-differentially private and accurate to within $s$ with confidence $p$ against $f$
Byzantine clients on data in a ball of radius $R$, we prove that the costs add:
$\min\bigl({(f+k)R/(n-f)},\,\sigma\sqrt{(f+k)/(n-2f-k)}\bigr)\le 2s$ for every $k$ with
$0<f+k$, $2f+k<n$ and $e^{k\varepsilon}(1-p)<p$, so privacy costs about as much as
$\log(p/(1-p))/\varepsilon$ extra corrupted clients.

Beneath these sits a reusable toolkit: Le Cam's two-point testing and
minimax-risk bounds; KL divergence, Pinsker's inequality and tensorization for the
clean-sample Gaussian floor $\Omega(\sigma/\sqrt n)$; Assouad's lemma; the arithmetic core of Fano's bound;
capacity bounds for quantized and private mechanisms from one packing lemma; a
Gilbert--Varshamov code behind the exponent of the $d\,R/(n\varepsilon)$ private
mean-estimation rate; and a high-probability form of the two-point floor.
\end{abstract}

\providecommand*{\arxivA}{}
\providecommand*{\arxivB}{}
\providecommand*{\arxivC}{}
\providecommand{\companionauthors}[1]{\ifx#1\empty\ourname\else A.~Sharma, K.~Parewa, S.~Kumar\fi}
\providecommand{\companionyear}[1]{\expandafter\companionyearof#1\relax}
\def\companionyearof#1#2#3\relax{20#1#2}
\providecommand{\companionstatus}[2][Preprint]{\ifx#2\empty #1, 2026\else arXiv:#2, \companionyear{#2}\fi}
\providecommand{\bylayout}[2]{#2}

\section{Introduction}\label{sec:intro}

A robustness guarantee says ``our aggregator tolerates $f$ Byzantine
clients.'' An \emph{optimality} guarantee says ``and no aggregator tolerates
more.'' The latter is the more fundamental statement and the harder one: it
quantifies over all possible algorithms. For Byzantine aggregation the
canonical optimality result is the breakdown threshold $f < n/2$ for $n$ clients, classical in
robust statistics~\cite{lopuhaa1991}: with at least half the clients corrupted, the
adversary can perfectly mimic an alternative honest population, and no rule can
resolve the ambiguity.

Statistical lower bounds of this kind are proved by reduction to
\emph{hypothesis testing}: if two parameter values $\theta_0, \theta_1$
induce data distributions $P_0, P_1$ that are close in total variation, then
no procedure can reliably tell them apart, so no estimator can be accurate
for both. The tools that make this precise are \emph{Le Cam's two-point
method} and its refinements, Fano's and Assouad's lemmas.

These methods are being mechanized in several places at once: in
Statlib~\cite{statlib2026}, the successor of Degenne and Luccioli's testing
library~\cite{degenne2024testing}, in Stat-Lean~\cite{statlean2026},
CausalSmith~\cite{causalsmith} and LTFP-Lean~\cite{ltfp2026}, and in three large collections
that grew quickly in late 2026, Formal Papers~\cite{formalpapers2026},
Tau Ceti~\cite{tauceti2026} and CSLib Frontier~\cite{cslibfrontier2026}. We developed our
toolkit concurrently with and independently of these projects, and Section~\ref{sec:related}
compares it with them component by component. What is specific to this paper is the application
to aggregation: the $n/2$ threshold that no rule passes, an error floor in terms of $f$ and $n$
under a variance budget, and a floor for one mechanism that is both private and robust. Related
forms of the first two appeared in concurrent work during the second half of 2026; we found the
floor for randomized mechanisms, and the third result, in no other development.

The development is the lower-bound layer of \leanfl{}, a library in
\Lean{}~\cite{demoura2021lean4} on top of \mathlib{}~\cite{mathlib2020} whose
achievability side, described in a companion paper~\cite{leanfl}, proves per-round
error bounds for Krum, the geometric median, the trimmed mean, Bulyan and centered
clipping, and convergence for the first four, each under its own condition on $f$. This paper reports only
the lower-bound layer.

Robustness is not the only constraint a deployed aggregator faces. Differential
privacy imposes a second obstruction of a different kind, a \emph{capacity} limit on
how many hypotheses a private mechanism can resolve. The security question is what
happens when one mechanism must meet both requirements. We prove that the costs add:
for an $\varepsilon$-differentially private mechanism that is accurate with confidence
$p$ against $f$ Byzantine clients, the Byzantine floor holds with $f+k$ in place of
$f$ in its numerators, for every $k$ with $e^{k\varepsilon}(1-p)<p$, that is, for $k$
up to about $\log(p/(1-p))/\varepsilon$.

\paragraph{Contributions.} All in \Lean{} and \mathlib{}, with no unproved steps and
only the three standard axioms. The first three are the results; the rest is the
reusable machinery beneath them.
\begin{enumerate}
\item \textbf{The breakdown point is $n/2$, in two senses} (Section~\ref{sec:opt}).
  For accuracy: no rule is $(f,s)$-resilient once $2f\ge n$, and the trimmed mean is
  $(f,0)$-resilient when $2f<n$. For the classical replacement breakdown point: every
  translation-equivariant rule breaks down once $2f\ge n$, while for $2f<n$ replacing
  any $f$ reports leaves the trimmed mean bounded.
\item \textbf{The quantitative Byzantine floor} (Section~\ref{sec:byzrate}). Under a
  variance budget $\sigma^2$, no rule is accurate to within less than half of
  $\sigma\sqrt{f/(n-2f)}$, whether it is deterministic or a randomized mechanism with
  confidence above $1/2$. A probability-free argument proves it, an oblivious
  adversary already forces it, and it grows without bound as $2f\to n$.
\item \textbf{One mechanism, private and robust} (Section~\ref{sec:single}). A
  single $\varepsilon$-DP mechanism accurate with confidence $p$ against $f$ Byzantine
  clients on reports of norm at most $R$ satisfies
  \[
    \min\Bigl(\tfrac{(f+k)R}{n-f},\;\sigma\sqrt{\tfrac{f+k}{n-2f-k}}\Bigr)\le 2s
  \]
  for every $k$ with $0<f+k$, $2f+k<n$ and $e^{k\varepsilon}(1-p)<p$. At $k=0$ this is the Byzantine floor;
  at $f=0$ it is a privacy floor with no adversary.
\item \textbf{Capacity bounds} (Sections~\ref{sec:capacity}, \ref{sec:dp} and~\ref{sec:concrete}): a
  deterministic rule with $b$-bit messages resolves at most $2^b$ separated targets, and
  an $\varepsilon$-DP mechanism with confidence $p$ at most $e^{k\varepsilon}/p$ if the inputs
  behind them are within $k$ record changes of a common one, both from
  one packing lemma. With a mechanized
  Gilbert--Varshamov code this forces $m\varepsilon=\Omega(d)$ for inputs $m$ changes apart, the
  exponent behind the
  $d\,R/(n\varepsilon)$ private mean-estimation rate (the step to the rate is on paper).
\item \textbf{The lower-bound toolkit} (Sections~\ref{sec:testing}--\ref{sec:gaussian},
  \ref{sec:multi} and~\ref{sec:whp}): Le Cam's testing and minimax-risk bounds; a $\chi^2$ bound and a
  KL, Pinsker and tensorization layer for the clean-sample Gaussian floor
  $\Omega(\sigma/\sqrt n)$; Assouad's lemma, proved by a coordinate-flip involution;
  the arithmetic core of Fano's multi-hypothesis bound together with its two
  measure-level ingredients; and a high-probability form of the two-point floor. Most of
  these components, and the capacity bound for private mechanisms, have independent
  mechanizations, listed in Table~\ref{tab:novelty}.
\item \textbf{Graphical results} (Section~\ref{sec:results}): plots of the main bounds,
  including the two-worlds construction run on six standard aggregation rules.
\end{enumerate}
A theorem-to-Lean map is in Table~\ref{tab:audit} (Appendix~\ref{app:audit}). The Lean
development will be made publicly available.

\section{The $f < n/2$ optimality of Byzantine aggregation}\label{sec:opt}

The Byzantine breakdown threshold has a fully deterministic proof that needs no
probability at all; it is the adversarial indistinguishability argument in its
purest form. We give it first because it is self-contained: nothing in this section
depends on the Le Cam machinery of
Sections~\ref{sec:testing}--\ref{sec:risk}. Model an aggregation rule
as a function $A : (\mathrm{Fin}\,n \to \R^d) \to \R^d$ on the $n$ client
reports.

\begin{definition}[\decl{IsResilient}]
$A$ is \emph{$(f,s)$-resilient} if for every honest value $\theta$ and
report vector $r$ that differs from the all-$\theta$ configuration in at
most $f$ coordinates (at most $f$ Byzantine clients), $\norm{A(r) -
\theta} \le s$.
\end{definition}

\noindent Using the constant-honest configuration makes this the
\emph{easiest} task an aggregator could face, so an impossibility here is a
strong lower bound. Some restriction of the honest configuration is in any
case unavoidable. Asking instead that the aggregate stay within $s$ of the
honest \emph{mean} for arbitrary honest reports is unsatisfiable by every rule
and every $s$ as soon as $f\ge1$, $n\ge2$ and $d\ge1$, by two worlds again: when one
client reports $v$ and the rest report $0$, the honest mean is $v/n$ if that
client is honest and $0$ if it is Byzantine, so $s \ge \norm v/(2n)$ for every $v$.
Section~\ref{sec:byzrate} replaces the constant configuration by a variance
budget, which is the quantitative form of the same repair.

\begin{theorem}[\decl{not\_isResilient\_of\_two\_mul\_le}]\label{thm:lb}
If $f \le n$ and $2f \ge n$, then for any two honest values
$\theta_0 \neq \theta_1$ with $\norm{\theta_0-\theta_1} > 2s$, \emph{no}
rule $A$ is $(f,s)$-resilient.
\end{theorem}

\noindent The witness is the ambiguous report vector with $n-f$ copies of
$\theta_0$ followed by $f$ copies of $\theta_1$. It differs from the
all-$\theta_0$ configuration in exactly $f$ coordinates, and from the
all-$\theta_1$ configuration in $n-f \le f$ coordinates. A resilient
aggregate would therefore have to be within $s$ of both $\theta_0$ and
$\theta_1$, forcing $\norm{\theta_0-\theta_1} \le 2s$ by the triangle
inequality, a contradiction. (The two coordinate counts are discharged by
injecting the relevant index sets into $\{0,\dots,n-f-1\}$ and
$\{0,\dots,f-1\}$.)

This is matched below the threshold:

\begin{theorem}[\decl{trimmedMean\_isResilient}, \decl{resilience\_threshold\_tight}]\label{thm:tight}
If $2f < n$, the coordinate-wise trimmed mean that drops $f$ values per side is
$(f,0)$-resilient: it
recovers the honest value \emph{exactly}. Hence the breakdown point is
exactly $n/2$: resilience is achievable below it and impossible at or above
it.
\end{theorem}

\noindent The positive direction is immediate from \leanfl{}'s verified
trimmed-mean error bound at clustering radius $R=0$: on a constant-honest
configuration the surviving order statistics are all equal to $\theta$.
The geometric-median objective is minimized at the honest value by an independent
and fully elementary route (\decl{geomMedianObjective\_isMinOn\_of\_majority}):
whenever a weak majority of the points coincide at $\theta$, the
reverse triangle inequality gives
$Q(x) - Q(\theta) \ge (\#\{p_i=\theta\} - \#\{p_i\neq\theta\})\,\norm{x-\theta} \ge 0$,
so $\theta$ minimizes $Q(x)=\sum_i\norm{x-p_i}$, with no subdifferential calculus
required. Theorems~\ref{thm:lb}~and~\ref{thm:tight} together are the mechanized
$f<n/2$ optimality for the accuracy notion.

\paragraph{The classical breakdown point.} Accuracy makes the threshold a statement
about every rule. The classical finite-sample replacement breakdown
point~\cite{donoho1983} asks a different question: can $f$ replaced reports carry the
output arbitrarily far? In that sense a constant rule never breaks down, so the
classical upper bound of $1/2$ is a statement about translation-equivariant rules,
those with $A(r+v)=A(r)+v$, such as the mean, the coordinate-wise median and the
trimmed mean. We prove both directions.

\begin{theorem}[\decl{breakdown\_of\_equivariant}, \decl{trimmedMean\_bounded\_under\_replacement}]\label{thm:breakdown}
(i) If $A$ is translation equivariant, $d\ge1$ and $2f\ge n$, then for every bound $B$
some replacement of at most $f$ entries of the all-zero dataset gives
$\norm{A(y)}>B$. (ii) If $2f<n$, replacing any $f$ entries of a dataset whose entries
have norm at most $R$ leaves the trimmed mean within $\min(\sqrt d,\,n/(n-2f))\,R$ of
the origin.
\end{theorem}

\noindent For (i), set $\lceil n/2\rceil$ entries of the zero dataset to $v$, or
$\lfloor n/2\rfloor$ entries to $-v$. The two corruptions differ by a translation, so
equivariance puts their outputs exactly $\norm v$ apart, and one of them has norm at
least $\norm v/2$. Part (ii) is the trimmed-mean error bound of the companion
library~\cite{leanfl} at center $0$.

\section{Le Cam's two-point testing bound}\label{sec:testing}

We work over a measurable space $\mathcal X$ of observations. The
statistics-facing total-variation distance is the supremum of the
event-probability gap:
\[
  \TV(P,Q) \;=\; \sup_{A \text{ measurable}} \,\bigl|P(A) - Q(A)\bigr|
\]
(\decl{tvDist}; for probability measures this lies in $[0,1]$. On paper it equals half
the $L^1$ distance. Current \mathlib{}, which gained a total-variation distance after the
version we pin, defines it as the full variation, twice ours. We do not mechanize these
identities: the Gaussian bounds below use only $\TV\le\int|p-q|$). We prove the defining bound
$|P(A)-Q(A)| \le \TV(P,Q)$ for every measurable $A$
(\decl{abs\_measure\_sub\_le\_tvDist}), nonnegativity, symmetry, and
$\TV \le 1$.

\begin{theorem}[\decl{testing\_error\_ge\_one\_sub\_tvDist}]\label{thm:testing}
For probability measures $P,Q$ and any measurable rejection region $A$
(reject ``$P$'' when the datum lands in $A$),
\[
  P(A) + Q(A^{c}) \;\ge\; 1 - \TV(P,Q).
\]
\end{theorem}

\noindent The proof is three lines: $P(A) + Q(A^c) = 1 + (P(A) - Q(A)) \ge
1 - |P(A)-Q(A)| \ge 1 - \TV(P,Q)$. The minimax form
(\decl{max\_testing\_error\_ge\_half}), in which the worse of the two errors is at
least $(1-\TV)/2$, is immediate from $\max \ge \mathrm{average}$. No test
can separate two hypotheses better than their total-variation distance
allows; this is the irreducible-error principle every lower bound invokes.

\section{The two-point minimax risk bound}\label{sec:risk}

To bound \emph{estimation} risk we reduce estimation to testing. Let
parameters live in a pseudometric space, with two values $\theta_0,\theta_1$
separated by $\mathrm{dist}(\theta_0,\theta_1) \ge 2s$.

\begin{theorem}[\decl{two\_point\_minimax\_risk\_ge}]\label{thm:risk}
For probability laws $P_0,P_1$ on the data and \emph{any} estimator
$\mathrm{est}$ whose loss is measurable and integrable under each law,
\begin{align*}
  \tfrac{s}{2}\,\bigl(1 - \TV(P_0,P_1)\bigr)
  \;\le\;
  \max\!\Bigl(&\textstyle\int \mathrm{dist}(\mathrm{est},\theta_0)\,dP_0,
              \bylayout{\;}{\\&}\textstyle\int \mathrm{dist}(\mathrm{est},\theta_1)\,dP_1\Bigr).
\end{align*}
\end{theorem}

\noindent Proof: take the rejection region $A = \{x : s \le
\mathrm{dist}(\mathrm{est}(x),\theta_0)\}$. Markov's inequality
(\decl{mul\_meas\_ge\_le\_integral\_of\_nonneg}) bounds each risk below by
$s\cdot P_j(\mathrm{loss}\ge s)$; the triangle inequality and the
$2s$-separation give $A^c \subseteq \{x : s \le
\mathrm{dist}(\mathrm{est}(x),\theta_1)\}$; Theorem~\ref{thm:testing}
gives $P_0(A) + P_1(A^c) \ge 1-\TV$; and $\max \ge \mathrm{average}$
closes it. This is the classical two-point method, now machine-checked. In
particular, when $P_0 = P_1$ (indistinguishable observations, $\TV = 0$),
the worst-case error is at least $s/2$ regardless of the estimator, which is the
seed of every impossibility result.

\paragraph{The statistical face.} Theorem~\ref{thm:lb} is
deterministic: a single ambiguous \emph{input} defeats every
deterministic rule. The probabilistic counterpart, which follows from the same
two-point bound, is that a single ambiguous \emph{law} defeats every
estimator \emph{in expectation}:

\begin{corollary}[\decl{indistinguishable\_minimax\_risk\_ge}]\label{thm:stat}
If two parameter values $\theta_0,\theta_1$ induce identical observation
laws $P$ (the indistinguishability that a Byzantine adversary controlling
$f \ge n/2$ clients can create by mimicking the alternative honest
population; this link is not mechanized), then every estimator with measurable, integrable
loss has worst-case expected loss at least $\mathrm{dist}(\theta_0,\theta_1)/4$.
\end{corollary}

\noindent This is Theorem~\ref{thm:risk} specialized to $P_0 = P_1$ (a direct
triangle-inequality argument gives $1/2$ in place of $1/4$). With Theorem~\ref{thm:lb} it gives
a deterministic and a statistical face of the $f<n/2$ barrier.

\section{Quantitative Gaussian lower bounds}\label{sec:gaussian}

The two-point machinery so far is qualitative: it converts \emph{any}
total-variation bound into a risk bound. A \emph{quantitative} statistical floor
needs an explicit TV bound for a concrete family. We supply this for the
Gaussian location family $N(\theta,v)$, building the requisite
information-theoretic toolkit, which \mathlib{} v4.13 lacks, from scratch.

\paragraph{Single sample, via $\chi^2$.} With no divergence machinery at all, a
completing-the-square / Cauchy--Schwarz argument bounds the $L^1$ distance of
two same-variance Gaussian densities by the square root of the Pearson $\chi^2$
(\decl{tvDist\_gaussianReal\_le}):
\[
  \TV\bigl(N(\theta_0,v),N(\theta_1,v)\bigr)\;\le\;\sqrt{e^{\delta^2/v}-1},
  \qquad \delta=|\theta_1-\theta_0|,
\]
since $\int p_1^2/p_0 = e^{\delta^2/v}$ is the $\chi^2$-divergence plus one.
Theorem~\ref{thm:risk} then gives a two-point Gaussian floor
(\decl{gaussian\_two\_point\_lower\_bound}): for separation
$\delta\lesssim\sqrt v=\sigma$ the worst-case error is
$\Omega(s)=\Omega(\sigma)$, the irreducible price on a single observation.

\paragraph{$n$ samples, via KL tensorization and Pinsker.} The $\chi^2$ bound is
single-sample; it does not improve with $n$. To reach the $\sqrt{1/n}$ rate one
tensorizes, and KL tensorizes additively, unlike $\chi^2$, whose $n$-sample form
grows exponentially. We build the KL layer:
\decl{klReal} ($\int p\log(p/q)$ for densities with $p,q>0$ everywhere; where $q=0<p$ the
\Lean{} integrand is $0$, not $+\infty$, so every KL result below assumes positive densities)
with Gibbs' inequality \decl{klReal\_nonneg}
(via $\log t\le t-1$); \textbf{Pinsker} \decl{pinsker\_density},
$(\int|p-q|)^2\le 2\,\mathrm{KL}(p\|q)$, the Cauchy--Schwarz lift of the scalar
transcendental inequality $3(t-1)^2\le(2t+4)(t\log t-t+1)$
(\decl{pinsker\_scalar}, a two-derivative convexity argument); the
\textbf{Gaussian KL} \decl{gaussian\_klReal},
$\mathrm{KL}(N(\theta_0,v)\|N(\theta_1,v))=\delta^2/(2v)$ (the cross term collapses
to a centered first moment that vanishes by reflection); and \textbf{KL
tensorization} \decl{klReal\_pi}, $\mathrm{KL}(\prod p\|\prod q)=n\,\mathrm{KL}$
(Fubini), hence \decl{gaussian\_pi\_kl},
$\mathrm{KL}\bigl(N(\theta_0,v)^{\otimes n}\|N(\theta_1,v)^{\otimes n}\bigr)
= n\delta^2/(2v)$. Pinsker now yields the $\sqrt n$-improved bound on the
product law, $\TV\le\sqrt{n\delta^2/v}$
(\decl{tvDist\_gaussianProduct\_sqrt\_le}), and the two-point method delivers:

\begin{theorem}[\decl{gaussian\_pi\_two\_point\_lower\_bound}]\label{thm:gpi}
For the $n$-fold i.i.d.\ Gaussian product law $N(\theta,v)^{\otimes n}$ (the
canonical \decl{Measure.pi}, identified with the joint-density law in
\decl{gaussianProduct\_eq\_pi}), any estimator $\mathrm{est}:\R^n\to\R$ with measurable,
integrable losses, and parameters with $v>0$, $0\le s$ and $2s\le|\theta_0-\theta_1|=\delta$,
\[
  \tfrac{s}{2}\Bigl(1-\sqrt{n\,\delta^2/v}\Bigr)
  \;\le\;
  \max_{j\in\{0,1\}}\int \mathrm{dist}(\mathrm{est},\theta_j)\,
    dN(\theta_j,v)^{\otimes n}.
\]
\end{theorem}

\noindent Choosing $\delta$ as a small enough multiple of $\sigma/\sqrt n$ keeps the factor in
parentheses bounded away from $0$, giving the classical $\Omega(\sigma/\sqrt n)$ floor for estimating a
Gaussian mean from $n$ samples. This floor is for clean samples; no adversary is
present. In the Gaussian model an adversary controlling a fraction $f/n$ can hide a
mean shift of order $\sigma f/n$, which gives a floor linear in $f/n$ of the form of
Yin et al.'s bound~\cite{yin2018byzantine}. We have not mechanized that
instantiation; it needs a contamination form of the two-point argument. Under a
variance budget instead of Gaussian tails, Section~\ref{sec:byzrate} proves the floor
$\tfrac\sigma2\sqrt{f/(n-2f)}$.

\section{The quantitative Byzantine rate}\label{sec:byzrate}

Section~\ref{sec:opt} settles the \emph{qualitative} question: once $2f \ge n$
no rule is resilient at all. It says nothing about the feasible regime. Yet even
for $f$ far below $n/2$ an aggregator cannot be exact, because the adversary can
hide a genuine shift of the honest mean inside the honest population's own
spread. Making that precise requires replacing the constant-honest configuration
by one carrying a \emph{variance budget}.

We say $A$ is $(f,\sigma,s)$-accurate (\decl{IsVarResilient}) when, for every
report vector admitting an honest set $H$ of size at least $n-f$ whose empirical
variance is at most $\sigma^2$, the aggregate lies within $s$ of $H$'s mean. The
hypothesis is bounded empirical variance, as is standard in work on robustness
coefficients~\cite{allouah2023mixing}, rather than Gaussianity. The achievability side
of \leanfl{} assumes instead that the honest spread is bounded, which is stronger;
Section~\ref{sec:conclusion} returns to this gap.

\begin{theorem}[\decl{not\_isVarResilient\_of\_lt\_sqrt}]\label{thm:byzrate}
Let $d\ge1$, $0 < f$, $2f < n$ and $\sigma\ge0$. No aggregation rule is $(f,\sigma,s)$-accurate once
\[
  2s \;<\; \Delta \;=\; \sigma\sqrt{\tfrac{f}{\,n-2f\,}}.
\]
\end{theorem}

The proof is a \emph{variance-budget indistinguishability} argument and uses no
probability at all: no Gaussians, no KL, no tensorization. One report vector,
$n-f$ zeros followed by $f$ copies of a vector $w$ with $\norm{w}=a$, admits two
legitimate honest readings, both of size exactly $n-f$: world~A takes the zeros
as honest (mean $0$, variance $0$), world~B takes the first $n-2f$ zeros
together with the $f$ copies of $w$ (mean $c\,w$, $c=f/(n-f)$). The empirical
variance of world~B equals $a^2 f(n-2f)/(n-f)^2$, so the budget $\le\sigma^2$ caps
$a \le \sigma(n-f)/\sqrt{f(n-2f)}$, at which point the two honest means are
exactly $\Delta$ apart. A rule accurate to $s$ on both would place a single
output within $s$ of two points $\Delta$ apart.

Two features are worth isolating. First, $\Delta \to \infty$ as $2f \to n$, consistent
with the threshold of Theorem~\ref{thm:lb}. That link is informal: the theorem assumes
$2f<n$, and at $\sigma=0$ its floor is $0$, so it does not imply Theorem~\ref{thm:lb}. What we
prove (\decl{isVarResilient\_zero\_iff\_isResilient}, for $f<n$) is that $(f,0,s)$-accuracy
and $(f,s)$-resilience are \emph{equivalent}, the constant-honest configuration being
exactly the zero-variance case, so both theorems concern one notion, which is not empty: the
trimmed mean is $(f,\sigma,\min(\sqrt d,\frac{n}{n-2f})\,\sigma\sqrt n)$-accurate
(\decl{trimmedMean\_isVarResilient}). Second, for $f \lesssim n/4$ the bound is
$\Theta(\sigma\sqrt{f/n})$, the Byzantine aggregation rate under bounded variance~\cite{karimireddy2021}
(under sub-exponential tails the optimal rate is linear in $f/n$~\cite{yin2018byzantine}).

The floor is tight up to a factor of four. The rule that returns the mean of the $n-f$ reports with
the least empirical variance has error at most $2\sigma\sqrt{f/(n-2f)}$. For honest sets of
exactly $n-f$ clients, the case our construction uses, this bound was mechanized concurrently in a
development on federated primal--dual optimization~\cite{fedpd2026}, not in \leanfl{}; averaging
over the subsets of size $n-f$ extends it, on paper, to larger honest sets.

\paragraph{Randomized rules.} The construction defeats randomized mechanisms too.
Call a mechanism $M$, which maps a report vector to an output law,
$(f,\sigma,s)$-accurate with confidence $p$ on the radius-$R$ ball
(\decl{IsVarResilientProb}) if, for every report vector whose entries have norm at
most $R$ and every admissible honest set $H$, the law $M(r)$ gives mass at least $p$
to the closed ball of radius $s$ around $H$'s mean. If $p>1/2$, the two readings of
one report vector each receive mass above $1/2$ from the same law, so their balls
meet, and
$\min\bigl(fR/(n-f),\,\sigma\sqrt{f/(n-2f)}\bigr)\le 2s$
(\decl{byzantine\_floor\_prob}). For large $R$ the minimum is the $\sigma$ term, so a
mechanism accurate at every radius obeys $\sigma\sqrt{f/(n-2f)}\le2s$
(\decl{byzantine\_floor\_prob\_unbounded}), and point masses recover
Theorem~\ref{thm:byzrate}. The radius is needed in
Section~\ref{sec:single}.

\paragraph{Which adversaries.} The construction uses one fixed report vector, so the
floor is forced already by an \emph{oblivious} adversary, one that chooses its reports
without looking at the honest ones; for a lower bound that is the stronger statement.
A natural objection is that a real adversary chooses after seeing the honest
gradients. Within one aggregation round this changes nothing, and we prove it:
writing $\decl{IsAdaptivelyResilient}$ for resilience against an adversary whose
reports are a function of the corrupted set and the entire honest configuration,
\begin{gather*}
  \decl{IsAdaptivelyResilient}\;A\;f\;\sigma\;s
  \quad\Longleftrightarrow\bylayout{\quad}{\\}
  \decl{IsVarResilient}\;A\;f\;\sigma\;s.
\end{gather*}
An adaptive adversary can only produce a report vector, and the worst case over
report vectors already includes it. The equivalence concerns a single round; we prove
no lower bound against adversaries that adapt across training rounds.

\section{Beyond two points: Fano and Assouad}\label{sec:multi}

Le Cam's method compares two hypotheses. Its two classical refinements,
Fano's inequality (many hypotheses) and Assouad's lemma (a hypercube of
them)~\cite{fano1961,assouad1983}, give lower bounds that grow with the number of
alternatives or with the dimension. We mechanize Assouad's lemma as an estimation
bound, and Fano's bound (in its reference-measure form, with the additive $\log 2$) as an
arithmetic core together with its two
measure-level ingredients.

\paragraph{Data processing, cheaply.} The multi-hypothesis arguments need to push
a KL divergence forward along a measurable partition,
\[
  \mathrm{KL}(P\|Q) \;\ge\; \textstyle\sum_j P(A_j)\log\bigl(P(A_j)/Q(A_j)\bigr).
\]
The textbook route is
Jensen's inequality against the tilted measure $q\,\mu$, which requires
\texttt{withDensity} plumbing and the lemma
\texttt{ConvexOn.\allowbreak map\_\allowbreak integral\_\allowbreak le}.
None of it is necessary. The elementary bound $\log t \le t-1$ that already powers Gibbs'
inequality gives the localized statement directly, once $p$ is compared against
the \emph{rescaled} density $c\,q$ with $c = P(A)/Q(A)$:
\[
  p\log\tfrac{p}{c\,q} \;\ge\; p - c\,q,
  \qquad \int_A (p - c\,q) \;=\; P(A) - c\,Q(A) \;=\; 0.
\]
The resulting \decl{klReal\_ge\_mul\_log} is a strict generalization of Gibbs: it
drops the normalization $\int p = \int q = 1$ and concludes
$P\log(P/Q) \le \mathrm{KL}(p\|q)$ for the actual masses, recovering Gibbs at
$P=Q=1$. In this unnormalized form it is precisely the \emph{integral log-sum
inequality}; current \mathlib{}, whose KL divergence postdates the version we pin, states it
for measures (\texttt{mul\_log\_le\_toReal\_klDiv}).

\begin{theorem}[Fano~\cite{fano1961}, arithmetic core; \decl{fano\_core}]\label{thm:fano}
For $M\ge2$ hypotheses with decision regions of reference masses $b_j>0$ satisfying
$\sum_j b_j \le 1$, correct-decision probabilities $a_j \ge 1-\varepsilon$, and numbers
$K_j\ge a_j\log(1/b_j)-\log 2$ of average at most $\beta$,
\[
  (1-\varepsilon)\log M - \log 2 \;\le\; \beta,
  \qquad\text{i.e.}\qquad
  \varepsilon \;\ge\; 1 - \frac{\beta + \log 2}{\log M}.
\]
\end{theorem}

With $a_j=P_j(A_j)$ and $b_j=Q(A_j)$ for the decision regions $A_j$, the binary-entropy
bound (\decl{binary\_entropy\_ge}) together with the two-cell data-processing bound
(\decl{klReal\_ge\_partition\_two}) shows that $K_j=\mathrm{KL}(P_j\|Q)$ qualifies, which gives the
usual statement with average divergence at most $\beta$. Both ingredients are
mechanized, but we have not composed them with \decl{fano\_core} into a single
measure-level theorem, so the mechanized statement is the arithmetic core. Birg\'e's
sharper lemma~\cite{birge2005}, which removes the additive $\log 2$, is not mechanized.
(Here $\varepsilon$ is an error level, not the privacy parameter of
Section~\ref{sec:dp}; the names follow \decl{fano\_core}.) The $\log M$ term is the
gain over Le Cam's two-point bound, which has none. The
striking part of the formalization is that the \emph{entire} development, including
data processing, the binary-entropy bound $a\log a + (1-a)\log(1-a) \ge -\log 2$,
and the step one expects to need Jensen for, reduces to $\log t \le t-1$ used
three times. In particular $\sum_j \log(1/b_j) \ge M\log M$ is not a concavity
argument but simply
$\sum_j \log(M b_j) \le \sum_j (M b_j - 1) = M\sum_j b_j - M \le 0$. No Shannon
entropy layer is required, and none is built.

\paragraph{Assouad's lemma~\cite{assouad1983}.} Embedding a hypercube $\{\theta_\omega :
\omega \in \{0,1\}^d\}$, with coordinate $k$ of $\theta_\omega$ equal to $\pm\tau$, $\tau\ge0$,
according to $\omega_k$, converts $d$ one-dimensional problems into a single
$d$-dimensional one.

\begin{theorem}[\decl{assouad\_average\_risk\_ge}]\label{thm:assouad}
If Hamming-adjacent hypotheses are $\alpha$-close in total variation, then for
every estimator with measurable, integrable coordinate losses the hypercube-averaged $\ell^1$ risk is
at least
$d\cdot(\tau/4)\cdot(1-\alpha)$.
\end{theorem}

The bound is linear in the dimension, which is the content of the lemma and the
reason it is the natural converse to dimension-dependent achievability. The
textbook proof averages over the cube and compares, per coordinate, the two
\emph{mixtures} over the remaining $d-1$ coordinates; finite mixtures of measures
and convexity of total variation are a substantial development \mathlib{} v4.13
does not supply. We avoid them entirely by pairing hypotheses directly under the
coordinate-flip involution $\omega \mapsto \omega^{\oplus k}$. With $\rho_k(\omega)$ the expected
loss in coordinate $k$ under hypothesis $\omega$,
\[
  2\sum_\omega \rho_k(\omega) \;=\; \sum_\omega\bigl(\rho_k(\omega) +
  \rho_k(\omega^{\oplus k})\bigr),
\]
and Theorem~\ref{thm:risk}, applied to an adjacent pair, bounds each paired sum from below. The constant becomes $\tau/4$ rather than the mixture argument's
$\tau/2$; the dimension dependence is identical.

\section{Capacity bounds}\label{sec:capacity}

Every bound so far limits accuracy by \emph{indistinguishability}: two
configurations, or two laws, that no rule can tell apart. A different and
orthogonal obstruction limits accuracy by \emph{capacity}: how many distinct
answers the rule can even emit. For federated learning this is not a curiosity;
bandwidth, rather than noise, is frequently the binding constraint.

\begin{theorem}[\decl{not\_accurateOn\_of\_two\_pow\_lt}]\label{thm:quant}
A deterministic rule whose output is determined by a $b$-bit message cannot be $s$-accurate
on a family of more than $2^b$ targets that are pairwise more than $2s$ apart.
Equivalently, accuracy $s$ on an $M$-point $2s$-separated family requires
$b \ge \log_2 M$.
\end{theorem}

The argument is finite and constructive (a pigeonhole collision in the code,
followed by the observation that one output cannot lie within $s$ of two targets
more than $2s$ apart) and needs neither measure theory nor probability.
Instantiated on the $2^d$ corners of the Assouad hypercube it says that
$d$-dimensional aggregation costs at least $d$ bits regardless of how much data
is available (\decl{not\_accurateOn\_hypercube}): the capacity companion to
Theorem~\ref{thm:assouad}.

\paragraph{A shared geometry.} Capacity limits need not be combinatorial. An
$\varepsilon$-differentially private mechanism~\cite{dwork2014} whose inputs lie within $k$ edits
of one another can resolve at most $e^{k\varepsilon}/p$ hypotheses with confidence $p$,
because group
privacy forces its output law to be nearly the same on all of them;
Sections~\ref{sec:dp}--\ref{sec:concrete} develop this, and
Section~\ref{sec:single} combines it with the Byzantine floor. What
matters here is that the two bounds have the \emph{same} proof: in \decl{Packing} both
consume a single geometric fact, \decl{Packing.pairwise\_disjoint\_closedBall}:
radius-$s$ balls around a $2s$-separated family are pairwise disjoint, so no
single output is acceptable as two hypotheses. After factoring through
\decl{Packing} the two theorems differ only in which capacity they bound, $2^b$
versus $e^{k\varepsilon}/p$, and a further resource, such as memory or round
complexity, plugs into the same slot.

\section{Differential privacy as a second capacity constraint}\label{sec:dp}

The soft capacity bound just sketched is the second obstruction of this paper.
This section develops it; Section~\ref{sec:single} combines it with the Byzantine
floor of Section~\ref{sec:byzrate} for a single mechanism.

\begin{definition}[\decl{IsDP}]
A mechanism $M : X \to \mathrm{Measure}\;Y$ with probability-measure values is $\varepsilon$-differentially
private with respect to an adjacency relation $\mathrm{Adj}$ when for all
adjacent $x, x'$ and every measurable $S$, $M(x)(S) \le e^{\varepsilon} M(x')(S)$.
\end{definition}

The adjacency relation is left abstract; instantiating it with ``differ in one
client's data'' gives the federated setting. Nothing in this section depends on
the choice; Section~\ref{sec:single} uses record adjacency. Privacy is a \emph{hypothesis}, not a sampler, so no result here depends
on a noise distribution. Two standard facts follow.

\begin{lemma}[Post-processing, \decl{IsDP.map}]
If $M$ is $\varepsilon$-DP and $T$ is measurable, then $x \mapsto T_*M(x)$ is
$\varepsilon$-DP.
\end{lemma}

\noindent The proof is three lines (the pushforward evaluates on preimages,
and the DP inequality is applied there), but the consequence is
architectural: an aggregation rule applied \emph{after} noising inherits the
privacy guarantee for free, so robustness and privacy can be designed
separately.

\begin{lemma}[Group privacy, \decl{IsDP.chain}]\label{lem:group}
If $\mathrm{AdjChain}\;k\;x\;y$ (i.e., $y$ is reachable from $x$ in $k$
adjacency steps) then $M(x)(S) \le e^{k\varepsilon} M(y)(S)$.
\end{lemma}

\paragraph{Why pure $\varepsilon$-DP and not R\'enyi.} R\'enyi DP is the modern
default because it composes tightly across training rounds. That is not what a
lower bound needs. A lower bound needs to say \emph{a private mechanism cannot
tell apart inputs that are a few edits apart}, which is exactly
Lemma~\ref{lem:group}; we therefore take pure $\varepsilon$-DP as the primitive
and obtain group privacy by a two-case induction on the chain. Everything below uses
privacy only through Lemma~\ref{lem:group}. R\'enyi DP implies a weaker form of group
privacy, so the bounds would change form under it.

\begin{theorem}[\decl{card\_mul\_le\_exp\_of\_isDP}]\label{thm:cap}
Let $M$ be $\varepsilon$-DP with probability-measure values, let $(A_j)_{j\in\iota}$ be finitely many
pairwise disjoint measurable acceptance regions, and suppose every input $x_j$ reaches a common
reference $x_{i_0}$, $i_0\in\iota$, in $k$ adjacency steps. If $M(x_j)(A_j) \ge p$ for every $j$, then
$|\iota| \cdot p \le e^{k\varepsilon}$.
\end{theorem}

The proof multiplies out exactly three facts:
\begin{gather*}
  p \le M(x_j)(A_j), \qquad
  M(x_j)(A_j) \le e^{k\varepsilon} M(x_{i_0})(A_j),\bylayout{\qquad}{\\}
  \textstyle\sum_j M(x_{i_0})(A_j) \le 1,
\end{gather*}
namely accuracy, group privacy and disjointness. No constant is chosen; the bound
is what those three give. Factoring the disjointness hypothesis through
\decl{Packing} (\decl{Packing.card\_mul\_le\_exp\_of\_isDP\_packing}) discharges
it from the geometry of Section~\ref{sec:capacity}, so the bound can be read in
closed balls around a packing; its quantized counterpart
(\decl{Packing.not\_accurateOn\_of\_quantized}) uses the same disjointness lemma, and the two
differ only in the capacity, $2^b$ versus $e^{k\varepsilon}/p$.

\section{One mechanism, private and robust}\label{sec:single}

Theorems~\ref{thm:cap} and~\ref{thm:byzrate} bound two different objects: a private
mechanism facing no adversary, and a deterministic rule with no privacy constraint.
Placed side by side (\decl{trilemma}) they are two separate bounds on two different
objects. A deployed aggregator is one mechanism that must be private and robust at
once, so the question is how the two costs combine. They add.

\begin{theorem}[\decl{private\_byzantine\_floor}]\label{thm:single}
Let $M$ be $\varepsilon$-DP for record adjacency (one client's report changes) and
$(f,\sigma,s)$-accurate with confidence $p$ on the radius-$R$ ball. Let $d\ge1$,
$\sigma,R\ge0$, and let $k$ satisfy $f+k>0$, $2f+k<n$ and $e^{k\varepsilon}(1-p)<p$.
Then
\[
  \min\Bigl(\tfrac{(f+k)\,R}{n-f},\;\sigma\sqrt{\tfrac{f+k}{\,n-2f-k\,}}\Bigr)
  \;\le\; 2s.
\]
\end{theorem}

\noindent At $k=0$ the condition on $p$ reads $p>1/2$, and the theorem is the
randomized Byzantine floor of Section~\ref{sec:byzrate}. At $f=0$ it is a privacy
floor with no adversary, $\min\bigl(kR/n,\,\sigma\sqrt{k/(n-k)}\bigr)\le 2s$
(\decl{private\_floor}). In between, the largest admissible $k$ is about
$\log(p/(1-p))/\varepsilon$, so privacy at level $\varepsilon$ costs about as much
as that many \emph{additional} Byzantine clients: $k$ enters the floor next to $f$. The two regimes of the minimum have familiar
shapes. In the first, the privacy part $R\log(p/(1-p))/(n\varepsilon)$ has the form of
the classical $R/(n\varepsilon)$ floor for data in a ball. In the second, the privacy
part $\sigma\sqrt{\log(p/(1-p))/(n\varepsilon)}$ has the form of the floor for private
mean estimation under a bounded second moment~\cite{kamath2020heavy}. That privacy
buys robustness against about $1/\varepsilon$ corrupted records is a known
theme~\cite{dworklei2009,georgiev2022privacy}; what we add is a machine-checked lower
bound in which both costs constrain the same mechanism.

\paragraph{The proof} extends the two worlds of Section~\ref{sec:byzrate}
(\decl{exists\_private\_two\_worlds}). World~A is the report vector with $n-f$ zeros
followed by $f$ copies of $w$, read with the zeros honest. World~B changes the first
$k$ reports to $w$ and is read with the $f+k$ copies of $w$ and $n-2f-k$ of the zeros
honest. Both readings have $n-f$ honest clients and variance at most $\sigma^2$ once
$\norm w$ is at most both $R$ and $\sigma(n-f)/\sqrt{(f+k)(n-2f-k)}$, and their means
are $\tfrac{f+k}{n-f}\norm w$ apart. The two report vectors differ in $k$ records, so
group privacy (Lemma~\ref{lem:group}) transfers world~B's acceptance event to
world~A's law at a factor $e^{k\varepsilon}$. If the two balls were disjoint, then
$p\le e^{k\varepsilon}M(r_A)(B_B)\le e^{k\varepsilon}(1-p)$, a contradiction.

\paragraph{Why the radius $R$.} The bounded domain is not a convenience. On all of
$\R^d$ (for $d\ge1$ and any $p>0$) no $\varepsilon$-DP mechanism is accurate: group
privacy across $n$ record
changes would force the output law on a single input to give mass at least
$e^{-n\varepsilon}p$ to every ball of radius $s$, and infinitely many of these are
disjoint. Without $R$ the hypotheses could never hold and the theorem would be
vacuous. With $R$ they can: a constant mechanism is $0$-DP and accurate with $s=R$ and
$p=1$ (\decl{isDP\_const}, \decl{IsVarResilientProb.const}), and our non-vacuity
script instantiates the theorem with it.

\paragraph{Scope.} The theorem is a lower bound in the central model,
where the server sees the reports and its output must be private. Allouah et
al.~\cite{allouah2023trilemma} study the distributed setting, where every message to
the server must be private, and there privacy and robustness interact more strongly.
That setting, and matching upper bounds, are left for future work.

\section{A concrete private floor}\label{sec:concrete}

Theorem~\ref{thm:cap} leaves the packing size $|\iota|$ abstract. We make it
concrete for private mean estimation in dimension $d$, where a hypercube and a
Gilbert--Varshamov code supply the dimension dependence that the one-dimensional
construction of Section~\ref{sec:single} lacks.

\paragraph{The construction.} A dataset is $n$ records in a radius-$R$ ball;
adjacency is a one-record change. For each hypercube corner
$\omega \in \{0,1\}^d$ we build a dataset whose empirical mean is exactly the
corner (for $1\le m\le n$; an identity we check on paper) $\theta_\omega = (\pm\tau)_k$: $m$ ``active'' records each set to
$(n/m)\theta_\omega$, the remaining $n-m$ set to $0$ (\decl{dataset}). Two corner
datasets differ only in the active records, so all $2^d$ lie within $m$ edits of
a reference (\decl{adjChain\_dataset}); the corners are pairwise $\ge 2\tau$
apart in $\ell_2$ (\decl{two\_mul\_le\_dist\_corner}). Note the corners are the
same hypercube as Assouad's (Section~\ref{sec:multi}) and the same separated
family as the quantization bound's: one construction, three obstructions.

\begin{theorem}[\decl{private\_mean\_hypercube\_bound}, \decl{private\_mean\_rate}]
\label{thm:concrete}
For any $\varepsilon$-DP mechanism that is an accurate mean estimator (within
$s$ of the corner $\theta_\omega$ with probability $p$ on each corner dataset, $s<\tau$),
$2^d \cdot p \le e^{m\varepsilon}$, and if $p \ge \tfrac12$ then
$(d-1)\log 2 \le m\,\varepsilon$.
\end{theorem}

Since $m \approx n\tau\sqrt d / R$ is the fewest active records that keep
$(n/m)\theta_\omega$ inside the radius-$R$ ball, and $s<\tau$, the second
inequality reads $s \gtrsim \sqrt d\,R/(n\varepsilon)$. That conversion is a
calculation on paper: the Lean construction (\decl{dataset}) does not constrain the
records' norm, so $R$ does not occur in the formal statement.

\paragraph{Closing the $\sqrt d$ gap: the optimal rate.} The floor above carries
a dimension factor $\sqrt d$; the textbook-optimal pure-DP rate is
$d\,R/(n\varepsilon)$. The looseness is structural: the full hypercube's
$2^d$ corners are spread over radius $\tau\sqrt d$, inflating the edit distance.
We remove it by replacing the hypercube with a \emph{Gilbert--Varshamov
code}: a subset $C\subseteq\{0,1\}^d$ of cardinality $2^{\Omega(d)}$ whose
codewords are pairwise Hamming-$\ge d/4$, hence (by the norm identity
$\lVert\theta_\omega-\theta_{\omega'}\rVert = 2\tau\sqrt{\mathrm{Ham}(\omega,\omega')}$,
\decl{dist\_corner\_eq}) pairwise $\ell_2$-separated by $\ge\tau\sqrt d$ while
concentrated in radius $O(s)$, so the edit budget drops to $m\approx 2ns/R$ with
no $\sqrt d$.

\begin{theorem}[\decl{exists\_code\_card\_ge\_real}, \decl{private\_mean\_optimal}]
\label{thm:optimal}
Let $d\ge4$. Some code $C$ has pairwise Hamming distance at least $\lfloor d/4\rfloor$
and satisfies $2^d\le|C|\cdot(4/3)^d\,3^{\lfloor d/4\rfloor}$. Moreover, if an
$\varepsilon$-DP mean estimator lands within $s<\tau\sqrt{\lfloor d/4\rfloor}$ of each corner
with probability $p\ge\tfrac12$, then $2^d \le 2\,(4/3)^d\,3^{\lfloor d/4\rfloor}\,e^{m\varepsilon}$.
\end{theorem}

\noindent Because $(4/3)\cdot 3^{1/4}<2$ (\decl{gv\_base\_lt\_two}), the
mechanized inequality forces $m\varepsilon = \Omega(d)$ (it is informative from $d=5$
on); reading that back
through the edit budget $m\approx 2ns/R$ gives the optimal
$s\gtrsim d\,R/(n\varepsilon)$. That last step is a calculation on paper, not
part of the formal statement. The rate itself was mechanized concurrently with and
independently of this work in FormalDP~\cite{formaldp2026}, which proves matching lower and
upper bounds for the mean of a distribution on a ball.

We initially expected Gilbert--Varshamov to require the sharp Hamming-ball
volume estimate $\sum_{i< d/4}\binom di\le 2^{d\,H(1/4)}$, a Stirling-type
development. It does not: we need only
$\sum_{i< d/4}\binom di\le \gamma^d$ for \emph{some} $\gamma<2$, which follows
from a single Chernoff bound, namely the binomial theorem
$\sum_{S\subseteq[d]}x^{|S|}=(1+x)^d$ (\mathlib{}'s \decl{Finset.prod\_add})
with $x=1/3$, together with the greedy maximal-code covering argument. No
entropy estimate is used. The Gilbert--Varshamov
bound~\cite{gilbert1952,varshamov1957} itself (\decl{exists\_code\_card\_ge})
is also proved in several independent \Lean{} projects, among them
LeanECC for $q$-ary codes~\cite{leanecc} and \texttt{complexitylib} for binary
codes~\cite{complexitylib}, while Coq's
\textsf{infotheo}~\cite{affeldt2014infotheo} covers specific code families but
not this existence bound. Here it drives the private lower bound.

\paragraph{The utility side.} Privacy is bought with noise, and noise costs
accuracy additively: if $\norm{y - \theta} \le s$ then
$\E\norm{y + Z - \theta} \le s + \E\norm{Z}$
(\decl{integral\_norm\_add\_noise\_le}), stated for an arbitrary normed space so
it applies to whole aggregates and to individual coordinates alike. Combined
with post-processing invariance this gives the design rule the architecture
rests on: a rule that is $s$-accurate before noising is
$(s + \E\norm{Z})$-accurate after, and remains $\varepsilon$-private through any
subsequent processing.

\section{High-probability floors}\label{sec:whp}

The two-point, Gaussian and Assouad bounds above are in expectation. For a deployed aggregator that leaves the
practically important question open: is the error large merely \emph{on average},
or does the estimator fail with constant probability? A large mean error could in
principle come from a rare catastrophic event.

\begin{theorem}[\decl{max\_prob\_error\_ge}]\label{thm:whp}
For two hypotheses separated by more than $2s$, every estimator whose error event at
$\theta_0$ is measurable (for instance every measurable estimator) satisfies
\[
  \tfrac{1}{2}\bigl(1-\TV(P_0,P_1)\bigr) \;\le\;
  \max_{j\in\{0,1\}} P_j\bigl(\mathrm{dist}(\mathrm{est},\theta_j) \ge s\bigr).
\]
\end{theorem}

No new machinery is needed, and the reason is instructive. Theorem~\ref{thm:risk}
is \emph{derived} from the testing bound by Markov's inequality, and the testing
bound is already a statement about probabilities; Markov is precisely the step
that discards that information. Reading the same argument without it yields the
high-probability form; the only additional ingredient is that the acceptance
region's complement is contained in the other hypothesis's error event, by the
triangle inequality and the separation. When the two hypotheses induce the
\emph{same} law, as in the Byzantine construction of
Section~\ref{sec:byzrate}, where both worlds emit an identical report vector,
the floor is the unconditional constant $1/2$
(\decl{max\_prob\_error\_ge\_half\_of\_eq}).

\section{Verified results and graphical evaluation}\label{sec:results}

Every theorem above is accepted by Lean with no unproved step, and
\texttt{\#print axioms} lists nothing beyond the three standard axioms. In total the
lower-bound layer consists of 138 theorems and 26 definitions in 22 files and 4{,}230
lines. Table~\ref{tab:sources} pairs each
mechanized result with its pen-and-paper source. The figures below are computed by
scripts that also check the claims they illustrate.

\begin{table}[tbp]
\centering
\caption{Classical results and their mechanized counterparts in this paper.}
\label{tab:sources}
\small
\begin{tabular}{@{}>{\raggedright\arraybackslash}p{0.33\linewidth}>{\raggedright\arraybackslash}p{0.2\linewidth}>{\raggedright\arraybackslash}p{0.37\linewidth}@{}}
\toprule
Result & Source & In this paper\\
\midrule
Two-point method & \cite{lecam1973} & Thms.~\ref{thm:testing} and~\ref{thm:risk}\\
Assouad's lemma & \cite{assouad1983} & Thm.~\ref{thm:assouad}, proved without mixtures\\
Fano's bound (arithmetic core) & \cite{fano1961} & Thm.~\ref{thm:fano}\\
Breakdown point $n/2$ & \cite{lopuhaa1991,donoho1983} & accuracy form (Thms.~\ref{thm:lb}, \ref{thm:tight}); replacement form (Thm.~\ref{thm:breakdown})\\
Rate $\sigma\sqrt{f/n}$ under bounded variance & \cite{karimireddy2021} & explicit floor $\tfrac\sigma2\sqrt{f/(n-2f)}$ (Thm.~\ref{thm:byzrate})\\
Rate linear in $f/n$ & \cite{yin2018byzantine} & not mechanized\\
Private capacity & \cite{hardt2010geometry,acharya2020dp} & Thm.~\ref{thm:cap}\\
Code existence & \cite{gilbert1952,varshamov1957} & Thm.~\ref{thm:optimal}\\
Privacy and robustness together & \cite{allouah2023trilemma} (distributed model) & one mechanism, central model (Thm.~\ref{thm:single})\\
\bottomrule
\end{tabular}
\end{table}

\begin{figure}[tbp]
\centering
\includegraphics[width=\figwidth]{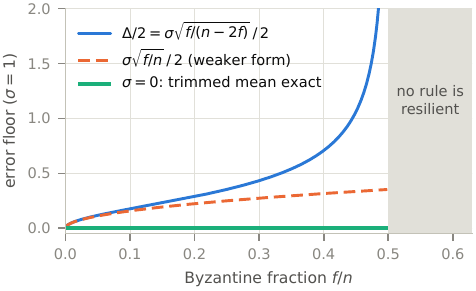}
\caption{The floor $\Delta/2$ of Theorem~\ref{thm:byzrate} against the Byzantine fraction
for $\sigma=1$, the weaker form $\tfrac12\sigma\sqrt{f/n}$, the exact trimmed mean at
$\sigma=0$ (Theorem~\ref{thm:tight}), and the region $f/n\ge1/2$ in which no rule is
resilient (Theorem~\ref{thm:lb}).}
\label{fig:floors}
\end{figure}

\paragraph{Byzantine floors.} Figure~\ref{fig:floors} shows the floor $\Delta/2$ of
Theorem~\ref{thm:byzrate} as a function of the Byzantine fraction, with $\sigma=1$. It
lies above the familiar form $\tfrac12\sigma\sqrt{f/n}$, a weaker floor that is also
mechanized (\decl{not\_isVarResilient\_of\_lt\_sqrt\_div}), and it grows without bound as
$f/n$ approaches $1/2$, where Theorem~\ref{thm:lb} rules out every rule. At $\sigma=0$,
below the threshold, the trimmed mean makes no error (Theorem~\ref{thm:tight}).

\begin{figure}[tbp]
\centering
\includegraphics[width=\figwidth]{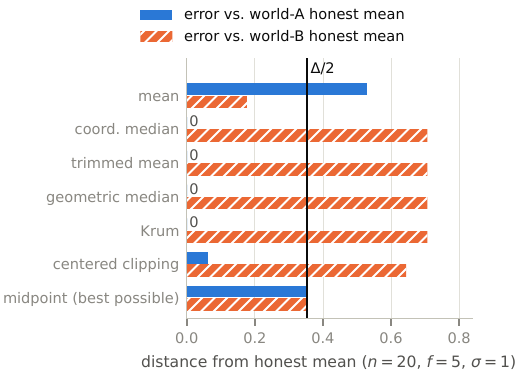}
\caption{Distances from the outputs of six rules, on the single report vector of the
two-worlds construction, to the honest means of world~A and world~B. Each rule's larger
distance is at least $\Delta/2$. Centered clipping has radius $0.25$ around the coordinate
median.}
\label{fig:worlds}
\end{figure}

\paragraph{The two worlds, on six rules.} Figure~\ref{fig:worlds} instantiates the
construction behind Theorem~\ref{thm:byzrate} with $n=20$, $f=5$ and $\sigma=1$, which
gives $\Delta=1/\sqrt2\approx0.707$. Six standard rules were run on the single report
vector, and for each output we recorded the distance to the honest mean of each world;
world~B's empirical variance is exactly $\sigma^2$, so both honest readings are
admissible. No rule gets closer than $\Delta/2\approx0.354$ to both means at once. The
plain mean is off by $0.530$ and centered clipping by $0.645$, while the coordinate
median, the trimmed mean, the geometric median and Krum return the world-A mean and are
therefore off by $0.707$ in world~B. Only the midpoint of the two means attains exactly
$\Delta/2$, the optimum for any output on this instance, and none of the standard rules
outputs it.

\begin{figure}[tbp]
\centering
\includegraphics[width=\figwidth]{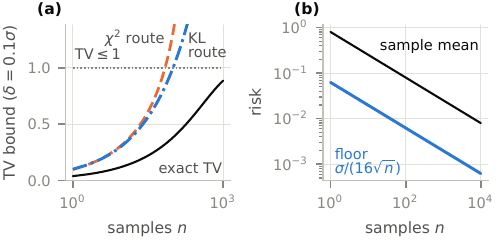}
\caption{(a) Bounds on the total variation between $n$-sample Gaussian laws at
separation $0.1\sigma$, with the exact value; total variation never exceeds $1$. The
$n$-sample $\chi^2$ curve is computed on paper; the KL curve is mechanized.
(b) The floor of Theorem~\ref{thm:gpi} at its best separation and the risk of the sample
mean, both of order $1/\sqrt n$.}
\label{fig:gauss}
\end{figure}

\paragraph{Gaussian floors.} Figure~\ref{fig:gauss}(a) compares the exact total
variation between $n$-sample Gaussian laws with two bounds: the $\chi^2$ route, whose
$n$-sample form we compute on paper (the mechanized $\chi^2$ bound of
Section~\ref{sec:gaussian} is for one sample), grows exponentially in $n$, while the
mechanized KL route grows like $\sqrt n$, the shape of the exact distance for small $n$. For large $n$
both exceed $1$, where a bound on total variation says nothing. Optimizing
Theorem~\ref{thm:gpi} over the separation gives the floor $\sigma/(16\sqrt n)$ shown in
panel (b). It decays at the rate $1/\sqrt n$, like the risk $\sigma\sqrt{2/(\pi n)}$ of
the sample mean (an optimal estimator), and sits below that risk by the constant factor
$12.8$.

\begin{figure}[tbp]
\centering
\includegraphics[width=\figwidth]{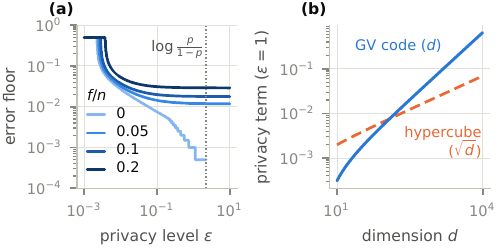}
\caption{(a) The floor $s\ge\tfrac12\min\bigl((f+k)R/(n-f),\,\sigma\sqrt{(f+k)/(n-2f-k)}\bigr)$
of Theorem~\ref{thm:single} at the largest admissible $k$, against the privacy level,
for four Byzantine fractions. (b) At $\varepsilon=1$, the hypercube and
Gilbert--Varshamov privacy terms of Section~\ref{sec:concrete} (on-paper conversions).}
\label{fig:tri}
\end{figure}

\paragraph{One mechanism.} Figure~\ref{fig:tri}(a) evaluates the floor of
Theorem~\ref{thm:single} at the largest admissible $k$, for $n=1000$, $R=1$,
$\sigma=0.1$, confidence $p=0.9$ and four Byzantine fractions, including $f=0$. For
small $\varepsilon$ privacy dominates and every curve rises; as $\varepsilon$ grows
the admissible $k$ falls to $0$ and the floor settles at the Byzantine term, which no
privacy budget removes ($f=0$ then has no floor at all). Panel (b) compares, at
$\varepsilon=1$, the two privacy terms of Section~\ref{sec:concrete}, both obtained by
the on-paper conversion described there: the hypercube term grows like $\sqrt d$, the
Gilbert--Varshamov term linearly, and the latter overtakes the former near $d=121$.

\section{Related work}\label{sec:related}

Le Cam's method and the minimax framework are classical in statistics
(Le~Cam~\cite{lecam1973}; Yu's exposition~\cite{yu1997assouad};
Tsybakov~\cite{tsybakov2009}). Their information-theoretic substrate is being
mechanized in several places at once, and Table~\ref{tab:novelty} lists, component by
component, the mechanizations we know of. Statlib~\cite{statlib2026}, the successor of
Degenne and Luccioli's \texttt{testing-lower-bounds}~\cite{degenne2024testing},
formalizes $f$-divergences, the data-processing inequality, KL tensorization, binary
hypothesis-testing risk and a generalized Fano bound for Bayes risk.
CausalSmith~\cite{causalsmith} mechanizes two-point, Fano and Assouad bounds and
Pinsker's inequality for causal inference, including a differentially private lower
bound. LTFP-Lean~\cite{ltfp2026} proves a two-point bound for squared loss and
Pinsker's inequality. Stat-Lean~\cite{statlean2026} contains two-point and Fano bounds, Pinsker's
inequality and a Gilbert--Varshamov packing. Three large collections that grew quickly in late 2026, Formal
Papers~\cite{formalpapers2026}, Tau Ceti~\cite{tauceti2026} and CSLib
Frontier~\cite{cslibfrontier2026}, each contain two-point, Fano and Assouad bounds,
Pinsker's inequality and a Gilbert--Varshamov bound. \mathlib{} pull requests have proposed an algebraic core of Le
Cam's method~\cite{mathlibpr39166} and a finite Pinsker
inequality~\cite{mathlibpr36637}. Current \mathlib{} defines Bayes and minimax risk, the KL
divergence with its data-processing inequality and chain rule, and a total-variation distance
(twice ours), all added after the version we pin, but no two-point bound and no Pinsker
inequality.
Coq's \textsf{infotheo}~\cite{affeldt2014infotheo} formalizes Shannon's coding
theorems, and Affeldt et al.~\cite{affeldt2024robust} verify a robust mean estimator in Coq,
an achievability result.

We developed our toolkit concurrently with and independently of these \Lean{} projects, against
\mathlib{}~v4.13. Of the last three rows of Table~\ref{tab:novelty}, two have mechanized
relatives, published between August and October 2026. For the threshold, \textsf{formal\_podc}~\cite{formalpodc2026}, a collection of verified results on
distributed computing, proves that at $n=2f$ no rule has a finite robustness coefficient, and
that for $f<n\le2f$ no deterministic algorithm is resilient for all admissible cost functions, a
lemma of Liu et al.~\cite{liu2021approximate}; Stat-Lean proves the replacement form for
location-equivariant estimators of real-valued data and computes the breakdown points of the mean,
the median and the trimmed mean, the first two of which are also in Tau Ceti. For the floor,
\textsf{formal\_podc} proves that the robustness coefficient of every rule is at least $f/(n-2f)$, a
statement that we compare with ours below. We found no other mechanization of the floor under a
variance budget, which also covers randomized mechanisms, or of the floor for one mechanism
that is both private and robust.

Other mechanized lower bounds with corrupted data concern different problems. Formal Papers
contains a theorem of Chen and Cherapanamjeri~\cite{chen2023barriers}: when a fraction $1/(d+1)$
of a distribution on $\R^d$ is contaminated ($d>3$), then for every estimator of the mean and
every $r$ some such distribution makes the Mahalanobis error at least $r$ with probability at
least $1/(d+1)$. It also contains floors of order $\sigma\sqrt\alpha$ for value estimation when a
fraction $\alpha$ of the rewards is contaminated, due to Maity and
Mitra~\cite{maity2025td,maity2026qlearning}, and a minimax bound for density estimation from
corrupted samples, due to Liu and Neykov~\cite{liu2025density}. LongTails~\cite{longtails2026}
proves lower bounds on the number of queries of first-order methods when some replies are
corrupted.

The differentially private analogues of Le~Cam, Fano and Assouad~\cite{acharya2020dp}
(pen-and-paper) inspire our capacity argument. The $\Theta(\sigma\sqrt{f/n})$ aggregation rate under
bounded variance is due to Karimireddy et al.~\cite{karimireddy2021} (Yin et
al.~\cite{yin2018byzantine} obtain a rate linear in $f/n$ under sub-exponential
tails); we add a machine-checked explicit floor, $\tfrac\sigma2\sqrt{f/(n-2f)}$, whose
divergence as $2f\to n$ is consistent with the classical threshold.

\begin{table}[tbp]
\centering
\caption{Mechanizations of the components of this paper that we know of (checked
December 2026). ``Collections'' are Formal Papers, Tau Ceti and CSLib Frontier; each of
them contains the component.}
\label{tab:novelty}
\small
\begin{tabular}{@{}>{\raggedright\arraybackslash}p{0.43\linewidth}>{\raggedright\arraybackslash}p{0.5\linewidth}@{}}
\toprule
Component & Also mechanized in\\
\midrule
Two-point testing and risk bounds & collections; Stat-Lean; CausalSmith; LTFP-Lean (squared loss); \mathlib{} PR (algebraic core); \mathlib{} (TV and risk definitions only)\\\addlinespace[2pt]
KL, Pinsker, tensorization & collections (Pinsker); Statlib; Stat-Lean (Pinsker); CausalSmith; LTFP-Lean; \mathlib{} PR (finite Pinsker); \mathlib{} (KL and chain rule, no Pinsker)\\\addlinespace[2pt]
Fano-type bounds & collections; Statlib (Bayes risk); Stat-Lean; CausalSmith\\\addlinespace[2pt]
Assouad's lemma & collections; CausalSmith\\\addlinespace[2pt]
Gilbert--Varshamov existence & collections; Stat-Lean; FormalDP; LeanECC; \texttt{complexitylib}\\\addlinespace[2pt]
Capacity bounds & private mechanisms: CSLib Frontier; Formal Papers; FormalDP; dp-theory-verified; $b$-bit messages: none found\\\addlinespace[2pt]
Impossibility at $2f\ge n$, both breakdown notions & accuracy: \textsf{formal\_podc} (robustness coefficient; deterministic optimization algorithms); replacement: Stat-Lean (real-valued data)\\\addlinespace[2pt]
Byzantine floor $\tfrac\sigma2\sqrt{f/(n-2f)}$ & robustness-coefficient form: \textsf{formal\_podc}; variance-budget form, randomized mechanisms: none found\\\addlinespace[2pt]
One mechanism, private and robust & none found\\
\bottomrule
\end{tabular}
\end{table}

\paragraph{The robustness-coefficient line.} A parallel strand quantifies robust
aggregation by the coefficient $\kappa$ of $(f,\kappa)$-robustness: Allouah et
al.~\cite{allouah2023mixing} proved that no rule can be $(f,\kappa)$-robust with
$\kappa<f/(n-2f)$ and that nearest-neighbor mixing attains that order, making
$\kappa \in \Theta(f/(n-2f))$ optimal, and Bareilles et
al.~\cite{bareilles2026multikrum} sharpen the analysis of Krum and MultiKrum
against an optimal notion $\kappa^\star$;
Ruan et al.~\cite{ruan2026unified} give matching upper and lower bounds in the
same currency. The lower bound of Allouah et al.\ and the main results of Bareilles et al.\
are verified in \textsf{formal\_podc}~\cite{formalpodc2026}. Our $\sigma\sqrt{f/(n-2f)}$ is the same
functional form for a different requirement. A finite $\kappa$ limits the error at every variance
at once, and so forces zero error at zero variance; accuracy at one budget $\sigma$ asks only for
error at most $s$ below that budget. Refuting this weaker requirement costs the factor $\tfrac12$.
What we add is a machine-checked proof for it, an elementary construction that uses no
probability, the extension to randomized mechanisms, the single-round equivalence for adaptive
adversaries, and the identification of $(f,0,s)$-accuracy with $(f,s)$-resilience. The rate
itself is known. Converting our achievability bounds, stated in the honest spread $R$, into
$\kappa$ form is future work and would not be tight: it loses a factor of about $n/f$, because our
argument bounds the displacement by the total spread and does not use that the corrupted fraction
is small.

\paragraph{Differential privacy, formalized.} DP mechanization is well
advanced. \sampcert{}~\cite{sampcert}, also in \Lean{}, gives a comprehensive
generic DP foundation (pure, approximate and zero-concentrated DP; composition; verified
discrete Laplace/Gaussian samplers powering production systems); DP has also been
formalized in Isabelle/HOL with continuous distributions~\cite{sato2024isabelle}, for
federated learning specifically in the Isabelle Insider and Infrastructure
framework~\cite{kammuller2025fl}; and a long line of relational program logics
(\textsf{apRHL}~\cite{barthe2012aprhl} and successors) verifies DP of programs.
Our \decl{IsDP} layer is complementary: it is the
minimal predicate a \emph{lower bound} needs, group privacy, meant to be
discharged by a foundation like \sampcert{}. All of these certify
that mechanisms \emph{are} private. \emph{Lower bounds} for private mechanisms, our subject,
have been mechanized as well, among them packing and fingerprinting bounds in CSLib
Frontier~\cite{cslibfrontier2026}, packing and Fano bounds in Formal
Papers~\cite{formalpapers2026}, a packing bound in dp-theory-verified~\cite{dptheory2026}, a
private minimax bound in CausalSmith~\cite{causalsmith}, bounds for estimating a mean in
lean-CKSD~\cite{cksd2026}, and in FormalDP~\cite{formaldp2026} the minimax rate of private mean
estimation and van Trees bounds for federated protocols. None of those we found bounds a private
mechanism whose inputs may be corrupted. Mechanized results that combine privacy with corruption are upper bounds or concern
learnability: Chen et al.~\cite{chen2026pure} verify a private and robust algorithm for sparse mean
estimation, and Formal Papers contains theorems of Ben-David et al.~\cite{bendavid2023} on which
classes of distributions can be learned privately and robustly. On the pen-and-paper side, the privacy--robustness--utility
trade-off is established: Guerraoui et al.~\cite{guerraoui2021dp} showed that the
classical approaches to privacy and Byzantine resilience in SGD are incompatible,
since composing them directly makes the guarantees degrade with the model dimension;
Allouah et
al.~\cite{allouah2023trilemma} gave the first tight analysis, in the distributed
model, and coined the term trilemma; the lower-bound machinery (DP analogues of Le~Cam, Fano and
Assouad, built on couplings, group privacy and
packing) is due to Acharya, Sun and
Zhang~\cite{acharya2020dp}, building on the packing/geometry approach of Hardt
and Talwar~\cite{hardt2010geometry}; and the black-box conversion of robust estimators into private ones is due to Hopkins
et al.~\cite{hopkins2023robust}. Our
contribution is a machine-checked lower bound for one
mechanism that is both private and robust. On the
verified-learning side, CertRL~\cite{vajjha2021certrl} mechanized
dynamic-programming convergence in Coq, and the companion paper~\cite{leanfl} the
\emph{achievability} side of Byzantine aggregation. The $n/2$ threshold itself is
classical in robust statistics~\cite{lopuhaa1991,donoho1983}; we contribute machine-checked
proofs of it in both notions, for vector-valued rules.

\section{Conclusion}\label{sec:conclusion}

We certified that the Byzantine breakdown point is $n/2$ in two senses: no rule is
accurate at or above it, every translation-equivariant rule breaks down there, and
the trimmed mean is exact (for accuracy) and bounded (for replacement) below it. We
then obtained the explicit floor $\tfrac\sigma2\sqrt{f/(n-2f)}$, which grows without bound
as $2f\to n$, holds for randomized mechanisms and is forced already by an oblivious
adversary.

For a single mechanism that is differentially private and Byzantine-accurate at once,
we proved that the two costs add: privacy at level $\varepsilon$ costs roughly as much as
$\log(p/(1-p))/\varepsilon$ extra Byzantine clients. Separately, privacy as a
capacity constraint, through a Gilbert--Varshamov code, yields the
$m\varepsilon=\Omega(d)$ exponent behind the $d\,R/(n\varepsilon)$ rate.

Beneath both sits the toolkit: Le Cam's two-point testing and risk bounds,
Assouad's lemma and the arithmetic core of Fano's bound, a KL/Pinsker/tensorization
layer yielding the clean-sample $\Omega(\sigma/\sqrt n)$ Gaussian minimax floor,
an orthogonal capacity obstruction, and a high-probability strengthening of the
two-point floor.

A recurring theme of the formalization is how little machinery the classical
arguments actually need once stated carefully. Data processing for KL, the
binary-entropy bound, and the step that looks like Jensen all reduce to
$\log t \le t-1$; Assouad's dimension dependence survives replacing mixtures by
an involution; and the high-probability bounds were already present in the testing
lemma, hidden by Markov's inequality. \mathlib{} has since gained some of the reusable parts from
other authors, among them the KL divergence, the unnormalized log-sum inequality and the
total-variation distance; upstreaming the rest (Pinsker's inequality, the two-point bounds, Fano's core,
Assouad's lemma) should build on those definitions and be coordinated with the projects in
Table~\ref{tab:novelty}.

\paragraph{Composing with verified samplers.} The DP development treats privacy
as a hypothesis, which is what makes it sampler-agnostic: a concrete mechanism
needs, for our results, a proof that it satisfies \decl{IsDP} for its adjacency relation
(with probability-measure values) and a bound on $\E\norm{Z}$. \sampcert{}~\cite{sampcert} is
the intended supplier. That composition is future work for a mundane reason:
\sampcert{} targets a toolchain newer than the \mathlib{}~v4.13 this library is
pinned to, and the pin is set by an unrelated dependency. Nothing in
Sections~\ref{sec:dp}--\ref{sec:concrete} would change, since the interface is
already the one a sampler must meet.

\paragraph{Limitations and future work.} The converse and the achievability bounds do not yet
combine into a rate-optimality theorem, because they are stated in
different quantities: the trimmed mean's per-round bound
$\min(\sqrt d,\,n/(n-2f))\,R$ from the companion library~\cite{leanfl} is in the honest
\emph{spread} $R$, while the converse is in the honest \emph{variance} $\sigma^2$.
The factor $\sqrt d$ of the coordinate-wise analysis is slack, not inherent: the
dimension-free bound $n/(n-2f)\cdot R$ removes it. Closing the remaining gap needs an
achievability bound under a variance budget, such as the one of~\cite{fedpd2026} cited in
Section~\ref{sec:byzrate}. Other natural extensions are a lower
bound against adversaries that adapt across rounds, the contamination form of the
Gaussian floor, and an oracle-complexity converse for Byzantine first-order
optimization, which needs a zero-chain construction unlike anything here.

\paragraph{Use of AI tools.} Generative AI tools helped with the \Lean{} proofs and with drafting
the text and figures. The authors reviewed and revised all content and take full responsibility
for it. Every result stated as mechanized is checked by \Lean{}'s kernel, however its proof was
written.

\appendix
\Needspace*{14\baselineskip}
\section{Paper--Lean correspondence}\label{app:audit}

\newcommand{\audithead}{\toprule Paper statement & Lean declaration & File \\ \midrule}
\newcommand{\auditcaption}{\caption{Every formal claim and its Lean declaration (module
\texttt{Lean4FL\slash LowerBounds\slash } unless a path is given).\label{tab:audit}}}
\bylayout{%
  \newcommand{\auditopen}{\begin{longtable}{@{}L{\auditA}L{\auditB}L{\auditC}@{}}
    \auditcaption\\ \audithead\endfirsthead \audithead\endhead \bottomrule\endfoot}
  \newcommand{\auditbreak}{}
  \newcommand{\auditclose}{\end{longtable}}%
}{%
  \newcommand{\audittab}{\begin{tabular}{@{}L{\auditA}L{\auditB}L{\auditC}@{}}}
  \newcommand{\auditopen}{\captiontype{table}\auditcaption\par\vspace{3pt}\audittab\audithead}
  \newcommand{\auditbreak}{\end{tabular}\par\audittab}
  \newcommand{\auditclose}{\bottomrule\end{tabular}\par}%
}
\begin{center}\auditsize\setlength{\lineskip}{0pt}
\auditopen
$\TV$ distance & \decl{tvDist} & \texttt{LeCam} \\
per-set bound & \decl{abs\_measure\_sub\_le\_tvDist} & \texttt{LeCam} \\
Thm.~\ref{thm:testing} & \decl{testing\_error\_ge\_one\_sub\_tvDist} & \texttt{LeCam} \\
\auditbreak
minimax testing form & \decl{max\_testing\_error\_ge\_half} & \texttt{LeCam} \\
Thm.~\ref{thm:risk} & \decl{two\_point\_minimax\_risk\_ge} & \texttt{MinimaxRisk} \\
Def.\ $(f,s)$-resilience, Thm.~\ref{thm:lb} & \decl{IsResilient}, \decl{not\_isResilient\_of\_two\_mul\_le} & \texttt{Optimality} \\
\auditbreak
Thm.~\ref{thm:tight} & \decl{trimmedMean\_isResilient}, & \texttt{Tightness} \\
& \decl{resilience\_threshold\_tight} & \\
geometric median, majority & \decl{geomMedianObjective\_isMinOn\_of\_majority} & \texttt{Aggregators\slash GeomMedian} \\
Cor.~\ref{thm:stat} & \decl{indistinguishable\_minimax\_risk\_ge} & \texttt{MinimaxRisk} \\
\auditbreak
Thm.~\ref{thm:breakdown} & \decl{breakdown\_of\_equivariant}, \decl{trimmedMean\_bounded\_under\_replacement} & \texttt{Breakdown} \\
\auditbreak
single-sample $\chi^2$ TV & \decl{tvDist\_gaussianReal\_le} & \texttt{GaussianTV} \\
single-sample floor & \decl{gaussian\_two\_point\_lower\_bound} & \texttt{GaussianTV} \\
KL, Gibbs, Pinsker & \decl{klReal}, \decl{klReal\_nonneg}, \decl{pinsker\_scalar},
  \decl{pinsker\_density}, \decl{klReal\_pi} & \texttt{KLDivergence} \\
\auditbreak
Gaussian KL, $n$ samples & \decl{gaussian\_klReal}, \decl{gaussian\_pi\_kl} & \texttt{GaussianKL} \\
product law, TV bound & \decl{gaussianProduct\_eq\_pi},
  \decl{tvDist\_gaussianProduct\_sqrt\_le} & \texttt{GaussianMinimax} \\
Thm.~\ref{thm:gpi} & \decl{gaussian\_pi\_two\_point\_lower\_bound} & \texttt{GaussianMinimax} \\
\auditbreak
\midrule
variance-budget model & \decl{IsVarResilient}, \decl{BoundedVariance} & \texttt{ByzantineRate} \\
Thm.~\ref{thm:byzrate} & \decl{not\_isVarResilient\_of\_lt\_sqrt} & \texttt{ByzantineRate} \\
general-radius form & \decl{not\_isVarResilient\_of\_lt} & \texttt{ByzantineRate} \\
\auditbreak
$\Omega(\sigma\sqrt{f/n})$ form & \decl{not\_isVarResilient\_of\_lt\_sqrt\_div} & \texttt{ByzantineRate} \\
$\sigma=0$ equivalence & \decl{isVarResilient\_zero\_iff\_isResilient} & \texttt{RateOptimality} \\
trimmed-mean accuracy & \decl{trimmedMean\_isVarResilient} & \texttt{Breakdown} \\
adaptive $=$ static & \decl{IsAdaptivelyResilient}, \decl{isAdaptivelyResilient\_iff\_isVarResilient} & \texttt{AdaptiveModel} \\
\auditbreak
adaptive floor & \decl{not\_isAdaptivelyResilient\_of\_lt\_sqrt} & \texttt{AdaptiveModel} \\
two-worlds construction & \decl{exists\_two\_worlds}, \decl{exists\_two\_worlds\_sharp} & \texttt{ByzantineRate} \\
\auditbreak
randomized accuracy, floor & \decl{IsVarResilientProb}, \decl{byzantine\_floor\_prob},
  \decl{byzantine\_floor\_prob\_unbounded} & \texttt{PrivateByzantine} \\
\midrule
integral log-sum & \decl{klReal\_ge\_mul\_log} & \texttt{Fano} \\
two-cell data processing & \decl{klReal\_ge\_partition\_two} & \texttt{Fano} \\
\auditbreak
binary entropy $\le \log 2$ & \decl{binary\_entropy\_ge} & \texttt{Fano} \\
Jensen-free $\sum\log$ step & \decl{sum\_log\_mul\_le\_zero} & \texttt{Fano} \\
Thm.~\ref{thm:fano} & \decl{fano\_core} & \texttt{Fano} \\
\auditbreak
hypercube / flip & \decl{cubeParam}, \decl{flipCoord} & \texttt{Assouad} \\
paired two-point step & \decl{coordRisk\_add\_flip\_ge} & \texttt{Assouad} \\
Thm.~\ref{thm:assouad} & \decl{assouad\_average\_risk\_ge} & \texttt{Assouad} \\
\auditbreak
minimax form & \decl{exists\_assouad\_risk\_ge} & \texttt{Assouad} \\
\midrule
Thm.~\ref{thm:quant} & \decl{not\_accurateOn\_of\_two\_pow\_lt} & \texttt{Quantized} \\
hypercube costs $d$ bits & \decl{not\_accurateOn\_hypercube} & \texttt{Quantized} \\
\auditbreak
packing / disjointness & \decl{Packing.pairwise\_disjoint\_closedBall} & \texttt{Packing} \\
hard capacity, re-derived & \decl{Packing.not\_accurateOn\_of\_quantized} & \texttt{Packing} \\
soft capacity, re-derived & \decl{Packing.card\_mul\_le\_exp\_of\_isDP\_packing} & \texttt{Packing} \\
\auditbreak
\midrule
$\varepsilon$-DP, post-processing & \decl{IsDP}, \decl{IsDP.map} & \texttt{Convergence\slash PrivateRobust} \\
Lem.~\ref{lem:group} (group privacy) & \decl{AdjChain}, \decl{IsDP.chain} & \texttt{Convergence\slash PrivateRobust} \\
\auditbreak
noise utility & \decl{integral\_norm\_add\_noise\_le} & \texttt{Convergence\slash PrivateRobust} \\
Thm.~\ref{thm:cap} & \decl{card\_mul\_le\_exp\_of\_isDP} & \texttt{PrivateLowerBound} \\
side-by-side form & \decl{trilemma} & \texttt{PrivateLowerBound} \\
\auditbreak
Thm.~\ref{thm:single} & \decl{private\_byzantine\_floor}, \decl{private\_floor} & \texttt{PrivateByzantine} \\
its construction & \decl{exists\_private\_two\_worlds} & \texttt{PrivateByzantine} \\
non-vacuity & \decl{isDP\_const}, \decl{IsVarResilientProb.\allowbreak{}const} & \texttt{PrivateByzantine} \\
\auditbreak
corner / dataset & \decl{corner}, \decl{dataset}, \decl{adjChain\_dataset} & \texttt{PrivateRate} \\
corner distances & \decl{two\_mul\_le\_dist\_corner} & \texttt{PrivateRate} \\
& \decl{dist\_corner\_eq} & \texttt{PrivateRateOptimal} \\
Thm.~\ref{thm:concrete} & \decl{private\_mean\_hypercube\_bound}, \decl{private\_mean\_rate} & \texttt{PrivateRate} \\
Gilbert--Varshamov & \decl{exists\_code\_card\_ge}, \decl{exists\_code\_card\_ge\_real}, \decl{subsetCount\_mul\_pow\_le} & \texttt{GilbertVarshamov} \\
\auditbreak
Thm.~\ref{thm:optimal} & \decl{private\_mean\_optimal}, \decl{gv\_base\_lt\_two} & \texttt{PrivateRateOptimal} \\
\midrule
Thm.~\ref{thm:whp} & \decl{max\_prob\_error\_ge} & \texttt{HighProbability} \\
existential form & \decl{exists\_prob\_error\_ge} & \texttt{HighProbability} \\
identical-law floor $1/2$ & \decl{max\_prob\_error\_ge\_half\_of\_eq} & \texttt{HighProbability} \\
\auditclose
\end{center}

\end{document}